\documentclass[pre,twocolumn,floatfix,superscriptaddress,aps,showpacs,
amsmath,amssymb,nofootinbib,nobibnotes]{revtex4}
\usepackage{amsmath,amssymb}
\usepackage{graphicx}

\usepackage{pslatex}

\begin{document}
\def\be{\begin{equation}} 
\def\ee{\end{equation}}
\def\bfi{\begin{figure}}
\def\efi{\end{figure}}
\def\bea{\begin{eqnarray}}
\def\eea{\end{eqnarray}}

\makeatletter
\renewcommand{\maketag@@@}[1]{\hbox{\m@th\normalsize\normalfont#1}}
\makeatother

\title{Reservoir computing for measure synchronization in a two-species bosonic Josephson junction: critical scaling and phase locking}

\author{Tianyang Zhang}
\affiliation{School of Science, Xi'an University of Posts and Telecommunications}

\author{Huawei Fan}
\affiliation{School of Science, Xi'an University of Posts and Telecommunications}

\author{Xingang Wang}
\affiliation{School of Physics and Information Technology, Shaanxi Normal University}

\author{Haibo Qiu}
\email[Corresponding author: ]{phyqiu@gmail.com}
\affiliation{School of Science, Xi'an University of Posts and Telecommunications}
\affiliation{Research Center for Intelligent Systems and Data Science, Xi'an University of Posts and Telecommunications}
\date{\today}

\begin{abstract}
We use parameter-aware reservoir computing (RC) to investigate the critical behavior of
measure synchronization (MS) and its relation to phase locking in a two-species bosonic
Josephson junction. Trained on time series at only a few interspecies interaction strengths,
the reservoir predicts a scaling law near the repulsive MS transition, with a critical
exponent of \(1/2\). The predicted trajectories also resolve separatrix crossing in phase
space as the interspecies interaction is varied. In the attractive regime, the reservoir
predicts that phase locking sets in at a weaker attraction than MS. Stronger intraspecies
interactions widen the gap between the phase-locking and MS thresholds.
The reservoir successfully predicts the linear relationship between the critical couplings
for phase locking and measure synchronization.
\end{abstract}

\pacs{05.45.Xt, 03.75.Mn, 07.05.Mh}

\maketitle
\section{Introduction}
\label{sec1}
Synchronization occurs when interactions coordinate the motion of coupled subsystems~\cite{Pikovsky2001,Boccaletti2002}. This coordination can take the form of phase locking, in which oscillators maintain a bounded phase difference~\cite{Rosenblum1996}, or complete synchronization, in which their instantaneous states coincide~\cite{Pecora1990}. In the latter case, contraction transverse to the manifold of identical states can drive trajectories toward that manifold~\cite{Pikovsky2001}. In Hamiltonian systems, Liouville's theorem requires the flow to preserve phase-space volume~\cite{Hampton1999}.
In this setting, Hampton and Zanette introduced measure synchronization (MS), in which
the subsystem trajectories cover the same phase-space region with identical invariant
measures without their instantaneous states necessarily coinciding~\cite{Hampton1999}.
Studies of coupled nonlinear Hamiltonian oscillators have characterized MS transitions
through averaged energies, phase-difference dynamics, and the overlap of subsystem
phase-space domains~\cite{Wang2003,Gupta2017}.
Further studies have identified critical scaling in coupled $\phi^4$
oscillators~\cite{Wang2003} and partial and complete MS in multi-oscillator Hamiltonian
systems~\cite{Wang2002Partial,De2018,Tian2019b}.
MS has also been extended to quantum many-body systems~\cite{Qiu2014} and investigated
in coupled quantum Harper systems~\cite{Sur2020} and hybrid quantum--classical
systems~\cite{Qiu2022}.
More recently, Jain et al. conducted the first experimental study of MS, identifying both in-phase and mixed-phase regimes in coupled camphor rotors~\cite{Jain2023}.

Superconducting Josephson junctions provide a physical realization of coupled phase oscillators and have served as a model system for studying synchronization~\cite{Rodrigues2016}.
For disordered series arrays, Wiesenfeld et al.~\cite{Wiesenfeld1996} predicted that reducing the spread of natural frequencies leads first to partial synchronization and then to complete phase locking. The atomic counterpart of a superconducting Josephson junction is the bosonic Josephson junction (BJJ), which can be realized with two weakly coupled Bose--Einstein condensates in a double-well potential~\cite{Gati2007}.
Interatomic interactions give rise to nonlinear Josephson oscillations and macroscopic
quantum self-trapping~\cite{Smerzi1997}, both of which have been observed
experimentally~\cite{Albiez2005}.
Atomic ac and dc Josephson effects have also been demonstrated
experimentally~\cite{Levy2007}.
In the semiclassical description, a two-species Bose–Einstein condensate in a double-well potential forms a Hamiltonian system of two bosonic Josephson junctions coupled by interspecies interactions~\cite{Ashhab2002}.
Previous studies have identified both phase locking between the Josephson oscillations of the two species and MS, with transitions between dynamical regimes controlled by the interspecies interaction strength~\cite{Qiu2010}.
Further studies of MS in this system have shown that the distance between the approaching phase-space boundaries obeys a scaling law with a critical exponent of \(1/2\) and that separatrix crossing, as revealed by analysis of Poincar\'e sections, underlies the MS transitions~\cite{Tian2013}.

In the original study of MS, Hampton and Zanette introduced the phase-difference drift
rate $\eta$ as an order parameter for the MS transition~\cite{Hampton1999}.
In the cases examined, the onset of MS marked the point at which \(\eta\) vanished and the phase difference became bounded.
However, in chaotic measure-synchronized states of coupled $\phi^4$ Hamiltonian
oscillators, intervals of phase locking can be interrupted by phase slips, showing that
MS does not necessarily imply persistent phase locking~\cite{Wang2003}.
Furthermore, studies of nondissipative coupled pendulums have shown that phase
locking can precede MS as the coupling
increases~\cite{Chen2014,Tian2018}.
MS requires identical invariant measures for the phase-space domain of the coupled
subsystems~\cite{Hampton1999}, whereas phase locking requires a bounded phase difference
between their oscillation phases without requiring identical amplitudes or instantaneous
states~\cite{Rosenblum1996}.
In a two-species BJJ, analysis of the subsystem orbital phases has likewise shown that
phase locking precedes MS as the attractive interspecies interaction is
strengthened~\cite{Qiu2010}.

Reservoir computing (RC) uses a recurrent network with fixed internal connection weights
and trains only the output weights~\cite{Lukosevicius2009}.
RC can also reproduce chaotic attractors and estimate Lyapunov exponents from
time-series data~\cite{Pathak2017}.
Parameter-aware RC introduces a parameter-control channel and is trained using time
series at several parameter values to infer dynamics and transitions at parameter values
not included in the training data~\cite{Kong2021,Kim2021,Fan2021}. 
Parameter-aware RC has been used to locate MS thresholds and track
order parameters in coupled Hamiltonian systems~\cite{Zhang2022Chaos}.
In coupled BJJs, this approach resolved several distinct forms of MS and their critical
couplings~\cite{Zhang2026MLST}. Critical scaling reveals the universality of continuous phase transitions, as systems with different microscopic dynamics can share the same
critical exponents~\cite{Stanley1999}. In a two-species BJJ, the MS transition
is associated with a separatrix crossing and a phase-space gap that
closes with a critical exponent of $1/2$, this value is the same as the surface magnetization exponent of the 2D Ising model~\cite{Tian2013}. Here we show that RC trained on trajectories at only a few interspecies
coupling strengths recovers critical scaling of the MS transition, even though the predicted MS threshold differs from
the model value.

In this paper, we use parameter-aware RC to reconstruct phase locking
and MS in a two-species BJJ.
By varying the parameter input of the trained reservoir, we examine the reconstruction
of phase locking and successive phase slips, together with local oscillations of the
phase difference, at interaction strengths not included in the training data.
We characterize MS using the order parameter and averaged subsystem energies, and
examine the phase-space domains and critical behavior near the transition through
Poincar\'e sections and the critical scaling of the distance between phase-space
boundaries in the reconstructed trajectories.
Finally, we compare the phase-locking and MS thresholds as the
intraspecies interaction strength varies, examining whether RC recovers both the
intermediate interval of phase locking without MS and the linear
relationship between the two thresholds.

The remainder of this paper is organized as follows.
Section~\ref{sec2} introduces the two-species BJJ model,
the characterization of MS and phase locking, and the parameter-aware RC framework.
Section~\ref{sec3} presents the reconstruction of the MS and phase-locking transitions and
examines the relationship between their transition thresholds.
Section~\ref{sec4} summarizes the main findings.

\section{Theoretical model}
\label{sec2}

\subsection{A two-species bosonic Josephson junction}
\label{sec:bjj}
Bosonic Josephson junctions (BJJ) can be realized using Bose--Einstein condensates
confined in a double-well potential~\cite{Albiez2005}, two coherently coupled internal
states of an atomic Bose--Einstein condensate~\cite{Zibold2010}, or two weakly coupled
magnon condensates in superfluid $^3$He-B~\cite{Autti2021}.
Within the two-mode approximation~\cite{Smerzi1997}, the mean-field Hamiltonian for a
two-species BJJ can be derived as follows~\cite{Ashhab2002,Qiu2010,Tian2023},
\begin{equation}
H_{\mathrm{tot}}=H_a+H_b+H_I,
\label{eq:bjj_hamiltonian}
\end{equation}
where
\begin{align}
H_\sigma
&=-\frac{u_\sigma}{2}S_\sigma^2
+v_\sigma\sqrt{1-S_\sigma^2}\cos\theta_\sigma,
\label{eq:species_hamiltonian}\\
H_I&=-u_{ab}S_aS_b.
\label{eq:interaction_hamiltonian}
\end{align}
Here, $\sigma=a,b$ labels the two atomic species, $H_\sigma$ describes the dynamics of a
single-species BJJ, and $H_I$ accounts for the interspecies interaction.
The normalized population imbalance is defined as
\begin{equation}
S_\sigma
=\frac{N_{\sigma,L}-N_{\sigma,R}}{N_\sigma},
\qquad
N_\sigma=N_{\sigma,L}+N_{\sigma,R},
\end{equation}
where $N_{\sigma,L}$ and $N_{\sigma,R}$ are the numbers of atoms of species $\sigma$ in
the two modes $L$ and $R$, respectively, and $N_\sigma$ is the conserved total atom
number of that species.
Thus, $S_\sigma\in[-1,1]$, with $S_\sigma=0$ corresponding to equal populations in the
two modes.
The variable $\theta_\sigma$ denotes the relative phase between the condensates of
species $\sigma$ in the two modes.
The parameters $u_\sigma$ and $u_{ab}$ denote the effective intraspecies and
interspecies interaction strengths, respectively, while $v_\sigma$ is the effective
tunneling rate governing coherent transfer between the modes.
Positive and negative values of $u_{ab}$ correspond to repulsive and attractive
interspecies interactions, respectively.

The dynamics is governed by Hamilton's canonical equations,
\begin{equation}
\dot{\theta}_\sigma
=\frac{\partial H_{\mathrm{tot}}}{\partial S_\sigma},
\qquad
\dot{S}_\sigma
=-\frac{\partial H_{\mathrm{tot}}}{\partial\theta_\sigma},
\label{eq:canonical_relations}
\end{equation}
where $\theta_\sigma$ and $S_\sigma$ form a canonically conjugate pair.
Substituting Eq.~\eqref{eq:bjj_hamiltonian} yields the equations of motion:
\begin{subequations}
\label{eq:bjj_motion}
\begin{align}
\dot{S}_a
&=v_a\sqrt{1-S_a^2}\sin\theta_a,
\label{eq:Sa_motion}\\
\dot{\theta}_a
&=-u_aS_a
-\frac{v_aS_a}{\sqrt{1-S_a^2}}\cos\theta_a
-u_{ab}S_b,
\label{eq:theta_a_motion}\\
\dot{S}_b
&=v_b\sqrt{1-S_b^2}\sin\theta_b,
\label{eq:Sb_motion}\\
\dot{\theta}_b
&=-u_bS_b
-\frac{v_bS_b}{\sqrt{1-S_b^2}}\cos\theta_b
-u_{ab}S_a.
\label{eq:theta_b_motion}
\end{align}
\end{subequations}

We set $u_a=u_b=u$ and $v_a=v_b=1$, and the initial conditions are
$\bigl(S_a(0),\theta_a(0),S_b(0),\theta_b(0)\bigr) =(0.2,0,0.4,0)$.

\subsection{Characterization of MS and phase locking}
\label{sec:synchronization}

MS occurs when the two subsystems share an identical invariant measure in their respective
phase-space domains, without requiring their instantaneous states to
coincide~\cite{Hampton1999}.
For the identical subsystem parameters considered here, we examine the averaged energies
of the two species and their phase-space domains.

The energy of species $\sigma$ is
\begin{equation}
\begin{split}
E_\sigma(t)
&=H_\sigma\bigl(S_\sigma(t),\theta_\sigma(t)\bigr)\\
&=-\frac{u_\sigma}{2}S_\sigma^2(t)
+v_\sigma\sqrt{1-S_\sigma^2(t)}
\cos\theta_\sigma(t),
\end{split}
\label{eq:species_energy}
\end{equation}
and its time average over an interval $T$ is
\begin{equation}
\langle E_\sigma\rangle_T
=\frac{1}{T}\int_0^T E_\sigma(t)\,dt.
\label{eq:average_energy}
\end{equation}
The averaged energies provide an auxiliary indicator of MS through the convergence of
the two energy branches.

To characterize MS more directly, we calculate the MS order parameter \cite{Chen2004,Gupta2017}
\begin{equation}
M
=1-\frac{1}{C}
\sum_{(i,j)\in\mathcal{O}}
\left(
\frac{n^a_{ij}-n^b_{ij}}
     {n^a_{ij}+n^b_{ij}}
\right)^2.
\label{eq:overlapping_parameter}
\end{equation}
Here the common $(S,\theta)$ plane is partitioned into cells, and $n^a_{ij}$ and
$n^b_{ij}$ count the sampled points of the two species in cell $(i,j)$, using the same
number of uniformly sampled points for both species.
The set $\mathcal{O}$ contains the cells visited by at least one species, and $C$ is the
number of such cells.
For the numerical evaluation of $M$, the region $(S,\theta)\in[-1,1]\times[-1,1]$ is
partitioned into a $50\times50$ grid.
Larger values of $M$ indicate closer agreement between the phase-space domains.
The parameter satisfies $0\leq M\leq1$: $M=0$ when the occupied cells of the two species
are disjoint, whereas $M=1$ when their visitation counts agree in every occupied cell.
We use $M$ as the primary numerical indicator of MS, with the averaged energies
providing supporting evidence.
For finite samples, $M$ quantifies the agreement between the phase-space domains at the chosen
phase-space resolution.

To characterize time-correlated dynamics, i.e., phase locking, we define the orbital
phase $\phi_\sigma$ from the direction of motion in the $(S_\sigma,\theta_\sigma)$
plane~\cite{Qiu2010,Tian2023}.
For samples at $t_n=n\Delta t$, define
\begin{align}
\delta S_{\sigma,n}
&=S_\sigma(t_{n+1})-S_\sigma(t_n),\\
\delta\theta_{\sigma,n}
&=\theta_\sigma(t_{n+1})-\theta_\sigma(t_n).
\end{align}
The unwrapped orbital phase is
\begin{equation}
\phi_{\sigma,n}
=\operatorname{unwrap}\!
\left[
\operatorname{atan2}
\left(
\delta\theta_{\sigma,n},
\delta S_{\sigma,n}
\right)
\right],
\label{eq:oscillation_phase}
\end{equation}
where $\operatorname{atan2}$ gives the quadrant-resolved direction angle and
$\operatorname{unwrap}$ denotes phase unwrapping.
The phase difference is
\begin{equation}
\Delta\phi(t)=\phi_a(t)-\phi_b(t).
\label{eq:phase_difference}
\end{equation}
Phase locking corresponds to a bounded unwrapped phase difference, without requiring
equal amplitudes or identical instantaneous states of the two species
\cite{Rosenblum1996}.
Phase slips of approximately $2\pi$ can appear in the unwrapped phase
difference~\cite{Osipov2003}.
For the trajectories considered here, persistent phase slips in the same direction cause
the unwrapped phase difference to accumulate over time.

Following Ref.~\cite{Hampton1999}, the phase-difference drift rate is defined as
\begin{equation}
\eta
=\lim_{t\rightarrow\infty}
\left|\frac{\Delta\phi(t)}{t}\right|.
\label{eq:averaged_phase_difference}
\end{equation}
For a finite observation interval $T$, we estimate it as $\eta_T=|\Delta\phi(T)|/T$.
For the trajectories considered here, phase locking gives $\eta\approx0$, whereas
persistent phase slips in the same direction give a nonzero value.
We assess $\eta$ together with the evolution of $\Delta\phi(t)$.

We define the characteristic oscillation frequency \(f\) as the frequency of the dominant nonzero Fourier component of the phase difference \(\Delta\phi(t)\)~\cite{Hampton1999}.
The interspecies interaction strengths at the attractive- and repulsive-coupling MS
transitions are denoted by $u_{c1}$ and $u_{c2}$, respectively. Throughout this work, the term negative-coupling refers to an attractive interspecies interaction (\(u_{ab}<0\)), while positive-coupling refers to a repulsive interspecies interaction (\(u_{ab}>0\)).
The negative-coupling phase-locking threshold is denoted by $u_p$.

\subsection{Parameter-aware reservoir computing}
\label{sec:rc}

We use parameter-aware RC to learn the dynamics of the two-species BJJ from time series
acquired at selected interspecies interaction strengths
\cite{Zhang2022Chaos,Zhang2026MLST}.
At sampling times $t_n=n\Delta t$, the input vector is
\begin{equation}
\mathbf{x}_n
=
\begin{bmatrix}
S_a(t_n) & \theta_a(t_n) &
S_b(t_n) & \theta_b(t_n)
\end{bmatrix}^{\mathsf T}.
\label{eq:rc_input}
\end{equation}
The input-to-reservoir module maps this vector to a reservoir of $D_r$ nodes through the
input weight matrix $\mathbf{W}_{\mathrm{in}}\in\mathbb{R}^{D_r\times4}$.
The parameter-control module supplies an additional input $\beta_n\mathbf{b}$, where
$\mathbf{b}\in\mathbb{R}^{D_r}$ is the parameter-coupling vector and $\beta_n=u_{ab}$
specifies the interaction strength associated with each input sample.
The entries of $\mathbf{W}_{\mathrm{in}}$ and $\mathbf{b}$ are independently drawn from
uniform distributions over $[-s_{\mathrm{in}},s_{\mathrm{in}}]$ and
$[-s_{\beta},s_{\beta}]$, respectively.
Here $s_{\mathrm{in}}$ and $s_{\beta}$ set the scales of the input and
parameter-coupling weights.

The reservoir state, represented by $\mathbf{r}_n\in\mathbb{R}^{D_r}$, is updated as
follows.
\begin{equation}
\begin{split}
\widetilde{\mathbf{r}}_{n+1}
={}&(1-\alpha)\mathbf{r}_n\\
&+\alpha\tanh\left(
\mathbf{A}\mathbf{r}_n
+\mathbf{W}_{\mathrm{in}}\mathbf{x}_n
+\beta_n\mathbf{b}
\right),
\end{split}
\label{eq:reservoir_update}
\end{equation}
where $\alpha$ is the leaking coefficient, $\mathbf{A}\in\mathbb{R}^{D_r\times D_r}$ is
the recurrent weight matrix, and $\tanh$ is the hyperbolic tangent activation function
applied componentwise.
Each entry of $\mathbf{A}$ is assigned a nonzero weight with probability $d$, with
nonzero weights drawn uniformly from $[-1,1]$.
The matrix is then rescaled to have spectral radius $\rho$.
Here $d$ is the connection probability of the reservoir.
The node states then undergo the transformation
\begin{equation}
r_{i,n+1}
=
\begin{cases}
\widetilde{r}_{i,n+1}^{\,2}, & i \text{ odd},\\
\widetilde{r}_{i,n+1}, & i \text{ even}.
\end{cases}
\label{eq:reservoir_transformation}
\end{equation}
The transformed state is used for both the next recurrent update and the readout.
The reservoir-to-output module provides a one-step prediction through the linear map
\begin{equation}
\widehat{\mathbf{x}}_{n+1}
=
\mathbf{W}_{\mathrm{out}}\mathbf{r}_{n+1},
\label{eq:rc_output}
\end{equation}
where $\mathbf{W}_{\mathrm{out}}\in\mathbb{R}^{4\times D_r}$ is the output weight
matrix.
Only $\mathbf{W}_{\mathrm{out}}$ is trained, while $\mathbf{A}$,
$\mathbf{W}_{\mathrm{in}}$, and $\mathbf{b}$ remain fixed.

Before collecting the reservoir states for training, we initialize the reservoir using a
short segment of the first training trajectory to reduce the influence of its initial
state.
In the training phase, the reservoir operates in the open-loop mode, driven by
trajectory segments at $m$ interaction strengths $\{\beta^{(k)}\}_{k=1}^{m}$.
The segments are supplied successively, with the reservoir state carried over between
segments.
The parameter input $\beta_n$ is held at the corresponding interaction strength within
each segment.
The reservoir states $\mathbf{r}_{n+1}$ and their target states $\mathbf{x}_{n+1}$ are
collected as columns of $\mathbf{R}\in\mathbb{R}^{D_r\times N_{\mathrm{tr}}}$ and
$\mathbf{X}_{+}\in\mathbb{R}^{4\times N_{\mathrm{tr}}}$, respectively, where
$N_{\mathrm{tr}}$ is the total number of training pairs.
The output weights are obtained by ridge regression using the combined reservoir
responses,
\begin{equation}
\mathbf{W}_{\mathrm{out}}
=
\mathbf{X}_{+}\mathbf{R}^{\mathsf T}
\left(
\mathbf{R}\mathbf{R}^{\mathsf T}
+\lambda\mathbf{I}
\right)^{-1},
\label{eq:ridge_regression}
\end{equation}
which minimizes $\|\mathbf{X}_{+}-\mathbf{W}_{\mathrm{out}}\mathbf{R}\|_{\mathrm F}^{2}
+\lambda\|\mathbf{W}_{\mathrm{out}}\|_{\mathrm F}^{2}$.
Here $\lambda>0$ is the regularization parameter, $\mathbf{I}$ is the $D_r\times D_r$
identity matrix, and $\|\cdot\|_{\mathrm F}$ denotes the Frobenius norm.

In the prediction phase, the trained output weights are held fixed, and the parameter
input is set to the interaction strength of interest.
Autonomous prediction starts from the reservoir state obtained after warm-up.
The network then operates in the closed-loop mode by feeding each predicted state back
as the next input while keeping the parameter input fixed.
As $u_{ab}$ is varied, we compare the phase-space domains, averaged subsystem
energies, and phase-difference dynamics obtained from the predicted trajectories with
those from direct numerical integration to examine the reconstruction of the MS and
phase-locking transitions.

\section{Results}
\label{sec3}

We examine whether parameter-aware RC can reconstruct the phase-locking and
measure-synchronization transitions of the two-species BJJ from trajectories sampled
with a limited number of interaction strengths.
We first consider the MS transition, then analyze the phase dynamics, and finally
investigate the relationship between the MS and phase-locking phase thresholds.
Results obtained by direct numerical integration and reservoir prediction are denoted by
Model and RC, respectively.
The equations of motion are integrated using the adaptive ninth-order
Runge--Kutta method Vern9.
The trajectories are sampled uniformly at $\Delta t=0.1$.
The state variables and the control parameter are supplied to the reservoir without
additional normalization.
As an empirical guideline for selecting the training duration,
we aim to include at least one full period of the slowest
envelope modulation in each training trajectory,
with half of this period as a minimum.

For the calculations in Secs.~\ref{sec:results_ms}
and \ref{sec:results_ps}, we use $u_a=u_b=u=1.2$
and $v_a=v_b=1$, with the initial conditions specified
in Sec.~\ref{sec:bjj}.
The reservoir hyperparameters for these calculations are
$(D_r,d,\rho,\alpha,s_{\mathrm{in}},s_\beta,\lambda)
=\allowbreak(800,1,0.18,1,1.09,1.09,10^{-9})$, with $d=1$ corresponding to a fully
connected reservoir.
The training trajectories are generated at $u_{ab}=-0.080,\allowbreak-0.072,\allowbreak-0.030,\allowbreak 0.008$, and
$0.010$, using the same initial conditions.
These sampled data points include both MS and non-MS samples.
At each training interaction strength, we use
$3\times10^3$ input--target pairs.
Before collecting the training responses, we initialize the reservoir state to zero and
warm it up using the first 99 samples of the trajectory at $u_{ab}=-0.080$ to reduce the
influence of its initial state.
The 100th sample of the same trajectory serves as the first training input.
The 99 warm-up samples are excluded from the output-weight fit.
The five segments, together with their corresponding values of $u_{ab}$, are supplied
sequentially to the reservoir.
The reservoir state is carried over between successive training segments without
reinitialization or additional warm-up.
Their combined responses are used to determine a single output matrix
$\mathbf{W}_{\mathrm{out}}$ from $1.5\times10^4$ training pairs.

After training, $\mathbf{W}_{\mathrm{out}}$ remains fixed.
Before autonomous prediction, we initialize the reservoir state to zero and warm it up
using the first 100 samples of the trajectory at $u_{ab}=-0.080$.
We save the resulting reservoir state and use the 101st sample of the same trajectory
as the first input for autonomous prediction.
For each interspecies interaction strength of interest, we use this same initial
reservoir state and input, set the parameter-control channel to the corresponding
$u_{ab}$, and feed each predicted state back as the next input.
No additional warm-up trajectory is supplied at the new interaction strength.
For MS, we compare the MS order parameter, the averaged subsystem energies, and the
Poincar\'e sections, together with the critical scaling of the gap between the
approaching phase-space domains.
For the phase dynamics, we compare the phase difference $\Delta\phi(t)$, its oscillation
frequency $f$, and the phase-difference drift rate $\eta$, and then examine the
relationship between the phase-locking and MS thresholds.

\begin{figure}[!t]
    \centering
    \includegraphics[width=\columnwidth]
    {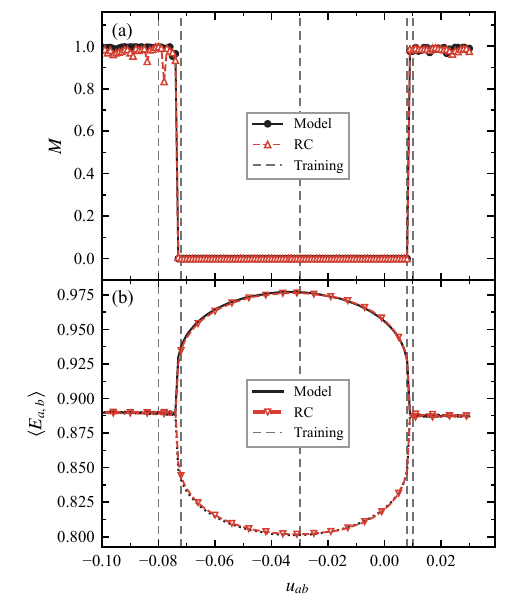}
    \caption{
    Reconstruction of the MS transition.
    (a) Order parameter $M$ versus interspecies interaction strength $u_{ab}$.
    (b) Averaged subsystem energies $\langle E_a\rangle$ and $\langle E_b\rangle$ versus interspecies interaction strength $u_{ab}$.
    Black and red denote Model and RC, respectively.
    Vertical dashed gray lines indicate the five training interaction strengths.
    }
    \label{fig:ms_transition}
\end{figure}

\begin{figure*}[!t]
    \centering
    \includegraphics[width=\textwidth]
    {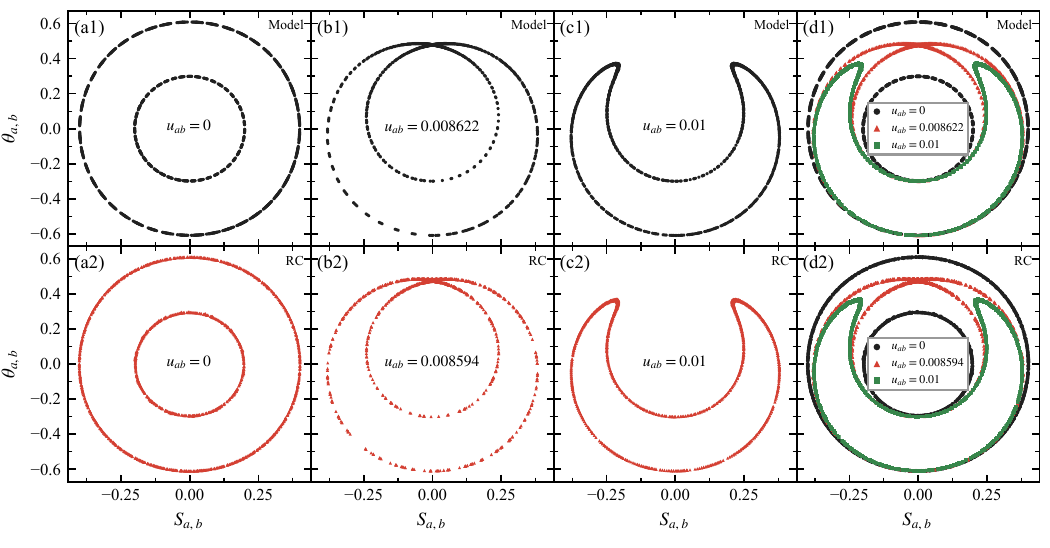}
    \caption{
    Poincar\'e sections for the non-MS state, the MS transition point, and the MS state
    at $u=1.2$.
    Panels (a1)--(c1) show Model results at $u_{ab}=0$,
    $u_{ab}=8.622\times10^{-3}$, and $u_{ab}=0.010$, respectively.
    Panels (a2)--(c2) show the corresponding RC results at $u_{ab}=0$,
    $u_{ab}=8.594\times10^{-3}$, and $u_{ab}=0.010$.
    Panels (d1) and (d2) overlay the three sections for Model and RC, respectively.
    Colors in the overlays distinguish interaction strengths, not species.
    Points from both species are displayed together.
    }
    \label{fig:poincare}
\end{figure*}

\subsection{Reconstruction of the MS transition}
\label{sec:results_ms}

We first examine how attractive and repulsive interspecies interactions induce MS, as
reflected in the MS order parameter $M$ shown in Fig.~\ref{fig:ms_transition}(a).
For weak attractive and repulsive interspecies interactions, the Model results give $M$
close to zero, indicating that the two species have non-overlapping phase-space domains.
MS is established when the attractive interspecies interaction becomes sufficiently
strong or when the repulsive interaction exceeds its critical strength, accompanied by a
sharp increase of $M$ toward unity.
Thus, both attractive and repulsive interactions can induce MS, giving rise to two
distinct transition points.
The transitions are asymmetric about $u_{ab}=0$, a larger interaction magnitude is
required to establish MS in the attractive case.
To locate the MS transitions with RC, we increase $u_{ab}$ from $-0.100$ to $0.030$
in increments of $10^{-3}$.
The MS transitions occur at $u_{c1}\approx-0.074$
for attractive interactions and $u_{c2}\approx0.009$
for repulsive interactions.
These approximate values describe the overall transition regimes; the more precisely
determined critical couplings used for the Poincar\'e sections and scaling analysis are
specified below.
The vertical dashed lines indicate the interspecies interaction strengths used to generate the
training trajectories.
RC reproduces both MS transitions and the sharp change in $M$ between values close to
zero and unity.
Both transition points lie between the interaction strengths used for training.

Figure~\ref{fig:ms_transition}(b) shows how the averaged energies $\langle E_a\rangle$
and $\langle E_b\rangle$ change across the two MS transitions.
For $u_{c1}<u_{ab}<u_{c2}$, the two species have unequal averaged energies, $\langle
E_a\rangle\neq\langle E_b\rangle$, and remain desynchronized.
The difference between the averaged energies increases away from either transition
toward the interior of this interval, while the two branches merge at the MS
transitions.
In the MS regimes, the two species have the same averaged energy, and the merged
branches remain nearly constant over the displayed coupling range.
The separation and merging of the energy branches are consistent with the distinct and
nearly identical phase-space domains identified by $M$.
RC reproduces the unequal averaged energies between the two critical interaction
strengths and their merger into a common branch in the attractive and repulsive MS
regimes.

To examine how the initially separated phase-space domains become shared at the MS
transition, we analyze the Poincar\'e sections in Fig.~\ref{fig:poincare}.
For species $\sigma$, we approximate the Poincar\'e section at $S_{\bar{\sigma}}=0$ by
retaining sampled points within the narrow band $|S_{\bar{\sigma}}|<0.005$, where
$\bar{\sigma}$ denotes the other species.
The additional condition $\theta_{\bar{\sigma}}\leq0$ selects the crossing direction in
the phase range considered here.
The retained points are plotted in the $(S_\sigma,\theta_\sigma)$ plane.
The sections show how the phase-space structure evolves from a non-MS state, through the
transition, to an MS state.

At $u_{ab}=0$, the sections of the two species form two nested, closed ring-shaped
curves [Fig.~\ref{fig:poincare}(a1)].
As the repulsive interaction increases toward
$u_{c2}^{\mathrm{Model}}\approx8.622\times10^{-3}$, the upper part of the inner ring
extends toward the outer ring, while the upper part of the outer ring bends inward.
The two approaching branches meet in the vicinity of $S=0$ and $\theta>0$ at the
transition, producing the X-shaped section known as a separatrix as shown in
Fig.~\ref{fig:poincare}(b1).
At $u_{ab}=0.010>u_{c2}^{\mathrm{Model}}$, the system is in
the MS regime [Fig.~\ref{fig:ms_transition}], and the section
is crescent-shaped [Fig.~\ref{fig:poincare}(c1)].
The change from separated rings to a crescent-shaped section is consistent with the
separatrix-crossing mechanism identified for MS in two-species BJJs~\cite{Tian2013}.
RC reproduces the two separated rings at $u_{ab}=0$, the approaching branches near its
critical coupling $u_{c2}^{\mathrm{RC}}\approx8.594\times10^{-3}$, and the
crescent-shaped section at $u_{ab}=0.010$
[Figs.~\ref{fig:poincare}(a2)--\ref{fig:poincare}(c2)].
The overlays in Figs.~\ref{fig:poincare}(d1) and \ref{fig:poincare}(d2) display the
separatrix crossing process.

\begin{figure}[!t]
    \centering
    \includegraphics[width=\columnwidth]
    {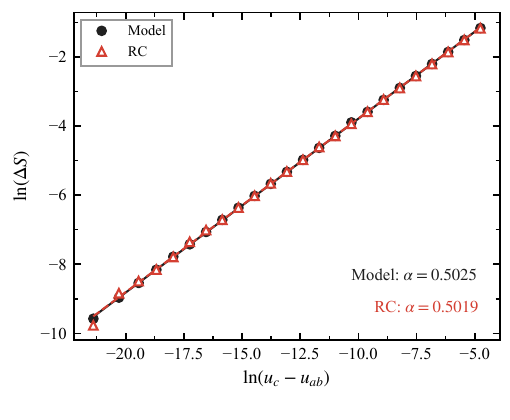}
    \caption{
    Critical scaling of the phase-space gap $\Delta S$ near the positive-coupling MS
    transition.
    Symbols denote Model and RC results, and lines are linear fits in logarithmic
    coordinates.
    Here $u_c=u_{c2}$ denotes the critical interaction strength for MS on the repulsive
    side.
    Each dataset uses its own critical value to define $u_c-u_{ab}$.
    The fitted exponents are $0.5025$ for Model and $0.5019$ for RC.
    }
    \label{fig:critical_scaling}
\end{figure}

We next examine the critical behavior near the positive-coupling MS transition.
Denoting the gap between the two approaching branches by $\Delta S$, we measure their
separation along the $\theta$ direction near $S=0$ on the positive-phase side.
A finite $\Delta S$ characterizes the separated phase-space domains on the non-MS side,
while its vanishing means gap closing.
To extract the gap, we define
\begin{equation}
\mathcal{C}_{\sigma}
=\left\{t:\ \lvert S_{\sigma}(t)\rvert<\epsilon,\
\theta_{\sigma}(t)\geq0\right\},
\end{equation}
where $\epsilon$ specifies a narrow sampling band around $S=0$.
The gap is calculated as
\begin{equation}
\Delta S=\max\left[
0,\,
\min_{t\in\mathcal{C}_b}\theta_b(t)
-\max_{t\in\mathcal{C}_a}\theta_a(t)
\right].
\label{eq:phase_space_gap}
\end{equation}

Figure~\ref{fig:critical_scaling} shows the dependence of $\Delta S$ on the distance
$u_c-u_{ab}$ from the positive-coupling transition.
Here $u_c=u_{c2}$ denotes the critical interspecies interaction strength for MS on the
repulsive side.
The critical couplings used for Model and RC are
$u_{c2}^{\mathrm{Model}}\approx8.6219705206\times10^{-3}$ and
$u_{c2}^{\mathrm{RC}}\approx8.5942415188\times10^{-3}$, respectively.
The transition points are determined separately from the Model
and RC trajectories, and the RC estimates do not coincide
exactly with the Model values.
The straight lines in logarithmic coordinates indicate the power-law relation
\begin{equation}
\Delta S \propto (u_c-u_{ab})^\alpha,
\label{eq:results_scaling}
\end{equation}
with fitted exponents $\alpha_{\mathrm{Model}}=0.5025$ and
$\alpha_{\mathrm{RC}}=0.5019$.
Both fitted exponents are close to $1/2$,
consistent with the critical exponent that has been reported
for the MS transition in the same model~\cite{Tian2013}.
Starting in the desynchronized regime $0<u_{ab}<u_{c2}$, we gradually increase the
repulsive interspecies interaction $u_{ab}$ toward the critical strength $u_{c2}$.
The gap between the initially separated phase-space domains decreases according to this
scaling relation and vanishes at the MS transition.
While $M$ identifies the MS transition, the scaling of $\Delta S$ characterizes how the
initially separated phase-space domains approach one another as $u_{ab}$ increases
toward $u_{c2}$.
RC reproduces the critical exponent for the MS transition with positive interspecies
interaction as obtained from Model.
This scaling relation is recovered from the predicted trajectories, although neither the
gap nor its critical exponent is included in the training target.

\subsection{Reconstruction of the phase-locking transition}
\label{sec:results_ps}

\begin{figure}[!tb]
    \centering
    \includegraphics[width=\columnwidth]
    {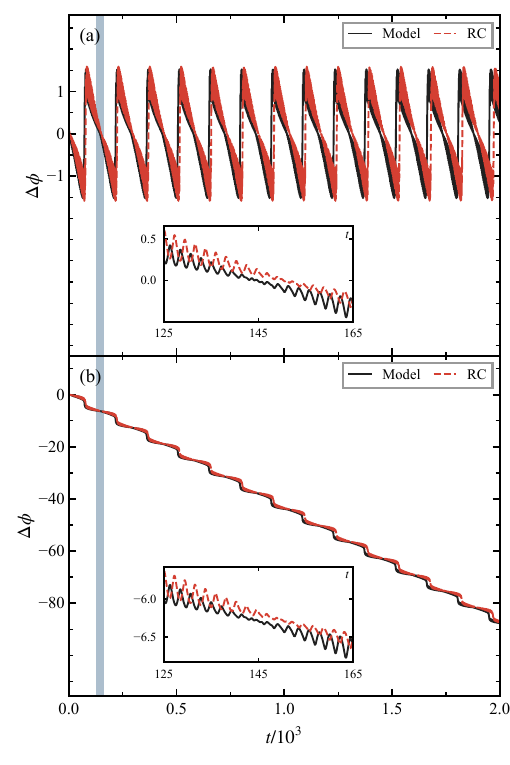}
    \caption{
    Reconstruction of phase-difference dynamics.
    (a) Motion with phase locking at $u_{ab}=-0.035$.
    (b) Motion without phase locking at $u_{ab}=-0.032$.
    Each inset enlarges the interval $125\leq t\leq165$, marked by the shaded band in
    the corresponding main panel.
    Black solid and red dashed curves denote Model and RC, respectively.
    The traces are shown without phase shifting, temporal alignment, or smoothing.
    }
    \label{fig:phase_dynamics}
\end{figure}

We now examine whether RC reproduces phase locking and phase slips in the relative phase dynamics 
of the two species.
Fig.~\ref{fig:phase_dynamics} compares the unwrapped phase difference $\Delta\phi(t)$ at
two interspecies interaction strengths on opposite sides of the negative-coupling phase-locking
threshold.
At $u_{ab}=-0.035$, the phase difference oscillates within a bounded interval, as
shown in Fig.~\ref{fig:phase_dynamics}(a).
The phase difference exhibits nonsinusoidal oscillations, with slow variations
alternating with rapid changes.
Despite these variations, the phase difference does not accumulate a net change over
successive oscillations.
The bounded oscillations of $\Delta\phi(t)$ indicate phase locking between the two
species.
RC reproduces phase locking, including the oscillation range and the nonsinusoidal
waveform of the phase difference.

When $u_{ab}$ increases from $-0.035$ to $-0.032$, the attractive interspecies
interaction becomes weaker, and the phase difference exhibits successive phase slips, as
shown in Fig.~\ref{fig:phase_dynamics}(b).
These phase slips appear as step-like decreases separated by intervals of slower phase
variation.
These decreases accumulate over time, so the phase is not locked.
The RC trajectory reproduces the successive phase slips and the resulting accumulation
of the phase difference.

The enlarged intervals in Fig.~\ref{fig:phase_dynamics} reveal a finer structure within
both types of motion.
Over $125\leq t\leq165$, the Model trajectories contain faster oscillations superimposed
on a slowly decreasing local trend.
The amplitudes of these oscillations vary within the interval, so the local evolution
cannot be represented by a smooth decrease alone.
The RC trajectories reproduce the faster oscillations and their amplitude variation,
although differences remain in peak positions and amplitudes.
The similar downward trends in the two enlarged intervals also clarify the distinction
between local motion and long-time phase locking.
The local decrease in Fig.~\ref{fig:phase_dynamics}(a) is part of a bounded oscillation,
whereas the repeated decreases in Fig.~\ref{fig:phase_dynamics}(b) accumulate through
successive phase slips.

\begin{figure}[!tb]
    \centering
    \includegraphics[width=\columnwidth]
    {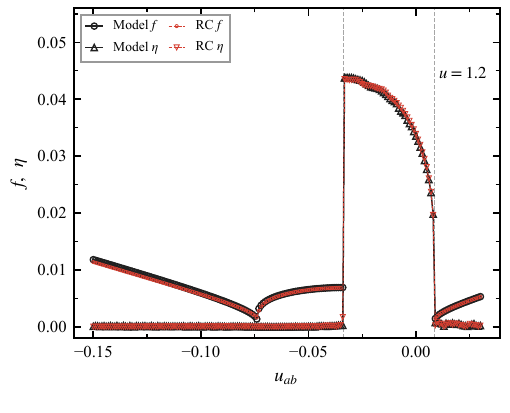}
    \caption{
    Phase-dynamics measures versus $u_{ab}$ at $u=1.2$.
    Open circles show the oscillation frequency of the bounded phase difference
    $f=1/T_{\mathrm{osc}}$.
    Open upward and downward triangles show the phase-difference drift rate $\eta$ for
    Model and RC, respectively.
    Black and red symbols denote Model and RC, respectively.
    The two vertical dashed lines delimit the region of successive phase slips in Model,
    as identified from $\eta$.
    Frequency data are shown only in the phase-locked regions, where the bounded phase
    difference has a defined oscillation period.
    Connecting lines guide the eye.
    }
    \label{fig:phase_order_parameters}
\end{figure}

We next increase $u_{ab}$ from $-0.150$ to $0.030$
in increments of $10^{-3}$ for both Model and RC
to examine the transitions between phase locking and phase slips.
Fig.~\ref{fig:phase_order_parameters} shows the oscillation frequency
$f=1/T_{\mathrm{osc}}$ of the bounded phase difference and the phase-difference drift rate
$\eta$.
When phase locking occurs, $\eta$ vanishes in the long-time limit, while $f$
characterizes the repeated oscillations of the bounded phase difference.
In the regime with successive phase slips, the phase difference accumulates over time
and $\eta$ is nonzero.
The frequency $f$ is shown only in the phase-locked regions where the bounded phase
difference has a well-defined oscillation period.
The two vertical dashed lines delimit the region of successive phase slips in Model, as
identified from $\eta$.

When $u_{ab}<u_{c1}$, the system exhibits both MS and phase locking.
As $u_{ab}$ increases toward $u_{c1}$, the attractive interaction weakens and $f$
decreases, reaching a minimum near $u_{c1}$.
This frequency minimum corresponds to a maximum in the oscillation period of the bounded
phase difference.
When $u_{c1}<u_{ab}<u_p$, MS is absent, but phase locking persists and $\eta$ remains
zero.
In this interval, $f$ increases again and then varies more slowly as $u_{ab}$ approaches
$u_p\approx-0.033$.
Thus, crossing the MS transition changes the oscillation period of the phase difference
without destroying phase locking.

When $u_p<u_{ab}<u_{c2}$, the phase difference exhibits successive phase slips, and
$\eta$ is nonzero.
Within this interval, $\eta$ decreases overall as $u_{ab}$ increases.
When $u_{ab}>u_{c2}$, both MS and phase locking are restored, $\eta$ returns to zero,
and a finite oscillation frequency reappears.
Thus, as $u_{ab}$ increases from the attractive to the repulsive regime, MS is first
lost at $u_{c1}$, phase locking is then lost at $u_p$, and both are recovered at
$u_{c2}$.
RC reproduces this sequence, the minimum and subsequent increase of $f$ near $u_{c1}$,
and the overall decrease of $\eta$ in the region of successive phase slips.

The two cases in Fig.~\ref{fig:phase_dynamics} illustrate this distinction.
At $u_{ab}=-0.035$, which lies between $u_{c1}$ and $u_p$, the system exhibits phase
locking without MS.
At $u_{ab}=-0.032$, which lies between $u_p$ and $u_{c2}$, the system exhibits
successive phase slips without MS.
In both cases, the averaged subsystem energies are unequal and $M$ is close to zero.
These results show that a bounded phase difference does not require equal averaged
subsystem energies or identical phase-space measures.
These features are obtained from the reconstructed trajectories, rather than from
directly fitting $f$ or $\eta$.

\subsection{Relation between the phase-locking and MS thresholds}
\label{sec:results_boundaries}

\begin{figure}[!tb]
    \centering
    \includegraphics[width=\columnwidth]
    {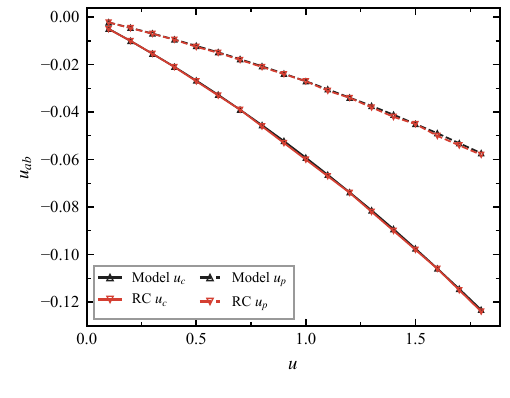}
    \caption{
    Negative-coupling MS and phase-locking thresholds as functions of the intraspecies
    interaction strength.
    Solid and dashed branches indicate the MS threshold $u_c$ and phase-locking threshold
    $u_p$, respectively.
    Here $u_c=u_{c1}$ denotes the negative-coupling MS threshold.
    Open black upward triangles and open red downward triangles denote Model and RC,
    respectively.
    Lines connecting sampled values guide the eye.
    }
    \label{fig:boundaries_vs_u}
\end{figure}

\begin{figure}[!tb]
    \centering
    \includegraphics[width=\columnwidth]
    {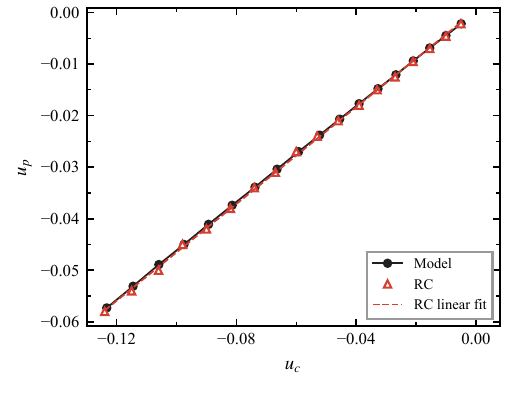}
    \caption{
    Linear relationship between the negative-coupling phase-locking threshold $u_p$ and MS
    threshold $u_c$.
    Here $u_c=u_{c1}$ denotes the negative-coupling MS threshold.
    Black circles and red triangles denote Model and RC, respectively.
    The red dashed line is a least-squares linear fit to the RC boundary pairs.
    }
    \label{fig:boundary_relation}
\end{figure}

The preceding results show that phase locking and MS need not occur at the same interspecies
interaction strength.
At $u=1.2$, the negative-coupling phase-locking threshold lies within the non-MS regime,
so phase locking can be established before the two species become measure synchronized.
We now examine how this relationship changes with the intraspecies interaction strength.
We increase the intraspecies interaction $u$ from $0.1$ to $1.8$ in increments of $0.1$
and determine the negative-coupling MS and phase-locking thresholds shown in
Fig.~\ref{fig:boundaries_vs_u}.
The resulting thresholds are denoted by $u_{c1}(u)$ and $u_p(u)$.
In Figs.~\ref{fig:boundaries_vs_u} and \ref{fig:boundary_relation}, the label $u_c$
refers to $u_{c1}$.

For each value of $u$, we train a separate RC model using
trajectories generated at that value of $u$ and five selected
values of $u_{ab}$.
The hyperparameters for each model are selected through
Bayesian optimization.
Within each model, $u$ is held fixed and only $u_{ab}$
is supplied through the parameter-control channel.
The phase-locking and MS thresholds are then determined from the predicted trajectories
as $u_{ab}$ is varied.

As the intraspecies interaction $u$ increases, both phase locking and MS require
stronger attractive interspecies interactions.
The magnitude of $u_{c1}$ increases more rapidly than that of $u_p$, so the interval
$u_{c1}<u_{ab}<u_p$, in which phase locking occurs without MS, widens with $u$.
Throughout the investigated range, $u_{c1}<u_p<0$, and the two boundaries do not cross.

This ordering distinguishes two successive changes in the collective motion.
Starting from the regime with successive phase slips, strengthening the attractive
interspecies interaction first brings the system across $u_p$, where the phase
difference becomes bounded and phase locking is established.
The phase-difference drift rate $\eta$ vanishes.
The phase-space domains for the two species nevertheless remain distinct until the
interaction reaches $u_{c1}$.
Only after this second transition is MS established.
The interval $u_{c1}<u_{ab}<u_p$ therefore supports phase locking without measure
synchronization.
The persistence of this interval over $0.1\leq u\leq1.8$ shows that phase locking before
MS is not restricted to $u=1.2$.

The RC results follow both Model boundary curves in Fig.~\ref{fig:boundaries_vs_u}.
They reproduce the shift toward stronger attractive coupling as $u$ increases, as well
as the more rapid variation of the MS threshold.
RC reproduces the ordering $u_{c1}<u_p<0$ and the widening interval $u_{c1}<u_{ab}<u_p$,
recovering the establishment of phase locking before MS as the attractive interaction is
strengthened.
This extends the reconstruction from the representative dynamics at fixed $u$ to the
evolution of both boundaries with the intraspecies interaction.

To examine their relationship more directly, Fig.~\ref{fig:boundary_relation} plots
$u_p$ against $u_{c1}$, with each pair corresponding to the same value of $u$.
Each RC pair consists of the MS and phase-locking thresholds
obtained from the RC trained at that value of $u$. The RC results agree with the Model results in Fig.~\ref{fig:boundary_relation},
both show a linear relation between the phase-locking threshold $u_p$ and the
MS threshold $u_{c1}$ over the investigated parameter
range. In the attractive regime, the linear relation gives phase locking a predictive role, the coupling at which phase slips cease can be used to estimate where the two species will begin to sample the same invariant measure. A related example occurs in underdamped superconducting Josephson junctions, where the damping determines the ratio of the retrapping current to the critical current~\cite{Fenton2008}. What sets the slope relating \(u_p\) to \(u_{c1}\) in the bosonic junction? Since separatrix crossing has been identified at the MS
threshold~\cite{Tian2013}, one way to address this question
is to compare the Poincar\'e sections as the attractive
interspecies interaction is strengthened from $u_p$ to
$u_{c1}$ at fixed $u$. This would show how the sections of the two species change
in shape and separation before the separatrix crossing
associated with MS. Repeating this comparison for different values of $u$ could
help clarify how these changes are related to the separation
between the phase-locking and MS thresholds.

\section{Conclusion}
\label{sec4}

Using trajectories sampled at only a few interspecies interaction strengths,
parameter-aware RC reconstructs the MS and phase-locking transitions in a
two-species BJJ. For both attractive and repulsive interspecies interactions, the reservoir
reproduces the merger of the two species' averaged energy branches at the
MS threshold. At the repulsive MS transition, the reconstructed Poincar\'e
sections also reveal how two initially separated rings approach one another
and give way to a crescent-shaped section. As the gap between the rings closes,
power-law fits to the Model and RC trajectories both yield exponents consistent
with the value of $1/2$ reported for this system~\cite{Tian2013}. The reservoir
recovers this scaling from the trajectories alone, without using the gap or
its scaling law as a training target.

RC reproduces phase locking and successive phase slips, including the local oscillations
of the phase difference.
It also reproduces how the oscillation frequency $f$ within the phase-locked regions and
the phase-difference drift rate $\eta$ vary with the interspecies interaction strength.
In the attractive regime examined here, phase locking is established before MS as the
attraction is strengthened.
The phase difference can therefore remain bounded while the two species have different
phase-space measures and unequal averaged energies.

Increasing the intraspecies interaction shifts both negative-coupling transition
thresholds toward stronger interspecies attraction.
The MS threshold shifts by a larger amount, widening the interval in which phase locking
occurs without MS. RC reproduces the
widening interval and the linear relation between the two transition
thresholds. The linear relation recovered by RC suggests that, in the attractive regime,
the disappearance of phase slips can serve as a quantitative precursor to MS.
At a value of $u$ withheld from the fit, the observed phase-locking threshold
could be used to predict the MS threshold, which could then be tested
independently by locating the merger of the averaged energy branches.

Testing the predicted relation between the two thresholds brings a broader
question in machine learning into focus, how should a fixed observation time
be allocated when learning a transition from trajectory data? Prediction
accuracy can depend on how observations are divided among trajectories
even at a fixed total sample size~\cite{Tu2024}, and forecasts of critical
transitions can also depend on where the training parameters are sampled
relative to the critical point~\cite{Kong2021}. The BJJ makes both issues
concrete. Near the phase-locking threshold, a short record can miss a phase
slip and make a drifting phase difference appear bounded. Near the repulsive
MS threshold, estimating the critical exponent requires resolving a narrowing
phase-space gap across several coupling strengths. Comparing longer records
at fewer couplings with shorter records at more couplings would test whether
a sampling strategy that reliably locates a transition also captures the
scaling law governing its approach.

\begin{acknowledgments}
Project supported by the National Natural Science
Foundation of China (Grant No. 12575027),
the Natural Science Foundation of Shaanxi Province
(Grant Nos. 2026JC-YBQN-001 and 2022JM-004),
and the Youth Innovation Team of Shaanxi Universities
(Grant No. 24JP177).
\end{acknowledgments}

\section*{Data availability}

The code used to reproduce the numerical results presented
in this study is publicly available at
\url{https://github.com/tyZhangResearch/reservoir-computing-bjj}.

\bibliography{references}

\end{document}